%% file: sigconf.tex
\documentclass[acmsmall,nonacm]{acmart}

\usepackage{booktabs}
\usepackage{tabularx}
\usepackage{array}

\AtBeginDocument{%
  }

\begin{document}

\title{The Personalities People See in AI: Characterizing and Evaluating LLMs Through Online Discourse}

\author{Han Li}
\affiliation{%
  \institution{National University of Singapore}
  \country{Singapore}
}
\email{han-li@nus.edu.sg}

\author{Zihan Liu}
\affiliation{%
  \institution{University of Illinois at Urbana-Champaign}
  \country{United States}
}
\email{zihanl18@illinois.edu}

\author{Fengyang Lin}
\affiliation{%
  \institution{Cornell University}
  \country{United States}
}
\email{fl354@cornell.edu}

\author{Xinyao Lyu}
\affiliation{%
  \institution{Tongji University}
  \country{China}
}
\email{2353274@tongji.edu.cn}

%\begin{teaserfigure}
%    \centering
%    \includegraphics[width=\textwidth]%{Concept.png}
%    \label{fig:teaser}
%\end{teaserfigure}

\begin{abstract}
As large language models (LLMs) become increasingly human-like, personality offers an important lens through which users interpret their behavior and differentiate among models. Yet little is known about how users themselves attribute and evaluate LLM personality in everyday discourse. We address this gap through a large-scale computational analysis of nearly 650,000 Reddit posts in user communities of ChatGPT, Claude, and Gemini from 340,000 users. Drawing on lexical personality psychology, we examine which traits users associate with LLMs, how those traits are evaluated, how perceived personality profiles differ across models, and how these perceptions change over time. We find that users broadly attribute LLM traits around warmth and competence, while stronger evaluative valence centers on interactional qualities such as consistency, adaptability, and responsiveness. Longitudinally, perceptions shift from more immediate judgments toward more dispositional understandings. Prosocial and relational traits remain positively valued, whereas interaction-related traits are more susceptible to evaluative recalibration over time.
\end{abstract}

\begin{CCSXML}
<ccs2012>
   <concept>
       <concept_id>10003120.10003121.10011748</concept_id>
       <concept_desc>Human-centered computing~Empirical studies in HCI</concept_desc>
       <concept_significance>500</concept_significance>
       </concept>
 </ccs2012>
\end{CCSXML}

\ccsdesc[500]{Human-centered computing~Empirical studies in HCI}

\keywords{personality, large language model, social perception, online community, public discourse, word embedding}

\maketitle

\section{Introduction}
General-purpose, customer-facing large language models (LLMs)-powered chatbots such as ChatGPT, Claude, and Gemini have become widely and deeply integrated into individuals' daily life, supporting both instrumental and socio-emotional uses ranging from routine task assistance, idea generation to psychological and emotional support~\cite{gottfried2026,AISI2025}. By mid-2026, both ChatGPT and Gemini had reached one billion users, with hundreds of millions engaging with these LLMs on a weekly basis~\cite{pierce2026chatgpt}. As one of the fastest-growing technologies in human history, the rapid expansion of LLM adoption has been accompanied by extensive public discourse, in which users share their experiences with, sentiments toward, and perceptions of LLMs with one another. For example, r/ChatGPT, an informal online community dedicated to discussions of the ChatGPT and AI, attracts approximately 1.4 million weekly visitors and 26,000 weekly contributions, making it one of the most visited communities on Reddit~\cite{reddit2026explore}. 

Unlike many preceding technologies, which primarily served as functional tools or mediated interactions between people, LLMs are designed to engage users through human-like interactions. Their generative language capabilities, socio-emotional responsiveness, and perceived or attributed "persona" make them particularly likely to elicit social perceptions and evaluations that extend beyond assessments of technological functionality and instead draw on interpretative frameworks traditionally applied to other social actors~\cite{jiang2024personallm, volkel2020developing,kovavcevic2024personality}. Personality traits represent one such framework that has long been studied in HCI to characterize machine behavior and examine how users respond to it. The seminal work by Nass et al~\cite{nass1995can}, for example, demonstrated that computer personalities can be constructed from a minimal set of cues and that users responded to these personalities in ways comparable to their responses to analogous human personalities. Extending this argument, Moon and Nass~\cite{moon1996real} showed that even when computers exhibited only limited social cues, users nevertheless perceived computer personalities as psychologically real. These earlier works suggest that personality characteristics encoded in machine behavior can be recognized and socially interpreted by users, consistent with the Computers as Social Actor (CASA) framework~\cite{nass1994computers}. Recent lab studies of AI chatbots further shows that when machines exhibit particular personality traits, users tend to evaluate those traits through familiar social-perceptual frameworks, which can in turn shape the perceived credibility of the information provided by the AI~\cite{byeon2026understanding}, their own self-perceptions~\cite{li2026ai}, and their perceptions of and trust toward the AI chatbots~\cite{zhou2019trusting,eder2026effects,hsieh2024ai}.

Alongside the growing body of work that seeks to design personality traits~\textit{into} AI chatbots, a parallel line of research has begun to examine the personality traits~\textit{"in"} AI chatbots themselves. Rather than treating personality as a design parameter imposed by researchers, this work asks whether chatbots exhibit relatively systematic patterns of linguistic and social behavior that can be meaningfully characterized using established personality frameworks (e.g.,~\cite{miotto2022gpt,serapio2023personality,lee2025llms,pan2023llms,bhandari2025evaluating}). The underlying assumption is that LLMs may display sufficiently coherent behavioral tendencies across interactions for researchers to infer a latent personality structure that can be reliably tested, much as personality psychology uses recurring patterns of behavior to characterize individual differences in humans. Moreover, the personalities simulated by LLMs appear to be readily legible to users in naturally occurring interactions. Across public discourse, users spontaneously describe different models using dispositional language such as warm, sycophantic, extroverted, irreverent, or otherwise socially distinctive~\cite{skorheim2026chatbot,booth2026nerdy,anotherbuilder2026llmpersonalities}. These perceived personality characteristics may further serve as an intuitive framework through which users make sense of LLM behavior. For example, unexpected behavioral changes in ChatGPT and Claude following model updates are interpreted by companies and users as "personality shift"~\cite{krylea2026personality,openai2025sycophancy,peters2025gpt4o,beautifulerror2026claude,sharlet2025claude}. 

These lay description and characterization therefore offer a useful lens into how users perceive LLMs through everyday experiences of interaction. This approach is grounded in the lexical tradition to personality, which assumes that socially meaningfully distinctions in personality become encoded in the trait descriptors people routinely use to characterize others~\cite{allport1936trait,goldberg1982ace,goldberg1993structure}. Existing research has largely approached LLM personality in controlled settings, either by infusing predefined personality traits into models or by inferring their personality profiles using psychometric frameworks such as the Big-Five Model. However, there is limited discussion and evidence regarding which traits become salient to users in their real-world use contexts and how users evaluate the valence of those traits. 

In the present study, we examine LLM personality that users experience and perceive in their everyday interactions with general-purpose LLMs, as well as how those traits are evaluated, through a large-scale computational analysis of public discourse across the user communities of ChatGPT, Claude, and Gemini. To systematically characterize these perceptions, we draw on Peabody's~\cite{peabody1987selecting} lexical trait framework, which provides a broad inventory of trait descriptors and higher-order bipolar personality dimensions (e.g., kind-unkind, warm-cold) for mapping naturally occurring discourse about LLMs onto the trait language people conventionally use to characterize others, while also allowing us to examine where the evaluations of these traits diverge when applied in human-AI interactions. The distinction between trait attribution and trait evaluation is important, as personality traits are inherently structured along evaluative dimensions associated with social desirability~\cite{peabody1970evaluative,saucier1994separating}. This evaluative component becomes even more consequential at the group level, where attributed traits can crystallize into stereotypes and role expectations~\cite{dorison2025rationality, charlesworth2021gender, charlesworth2022historical}. 

This work makes three contributions to the emerging body of HCI research in AI personality. \textbf{First,} we extend the nascent user-centered work on LLM personality by examining the traits that users articulate, attribute to, and evaluate in relation to general-purpose LLMs through naturally occurring online discourse. Complementing studies that assess personality from model outputs or elicit user perceptions through surveys and interviews, our approach captures perceptions that users independently chose to express when sharing their experiences with LLMs. \textbf{Second}, we move beyond the warmth-competence framework that has often structured research on perceptions of AI and other interactive technologies~\cite{liu2024understanding,gilad2021effects,biancardi2017could,mckee2023humans,harris2023social} by identifying the broader behavioral and dispositional qualities that users come to value or devalue in LLMs. \textbf{Third}, we introduce a longitudinal perspective by showing how both trait attribution and evaluation shift from the early emergence of consumer-facing LLMs to their present-day normalization and widespread adoption. This temporal lens underscores that users’ perceptions of LLM personality are not static, but vary in both perceptual focus and evaluative meaning over time.

\section{Related Work}

\subsection{A Lexical Approach to Personality Traits}
Humans have a fundamental tendency to make sense of their social world by categorizing others and inferring meaningful differences among individuals. Such categorization serves as an efficient cognitive mechanism for guiding subsequent impression formation and judgment~\cite{fiske1990continuum,rhodes2019development}. One particular universal means through which people categorize and communicate these individual differences is personality traits--relatively enduring styles of thinking, feeling, and acting~\cite{mccrae1997personality}. On the one hand, the universality of personality traits is reflected in the fact that all human languages contains terms for characterizing personality traits~\cite{mccrae1997personality}. Building on this premise, the lexical approach to personality proposes that personality traits, and their assessment, are intimately bound with natural language~\cite{allport1936trait,goldberg1993structure,goldberg1982ace}. On the other hand, highly similar structures of personality have been identified across distinct language families and cultures~\cite{mccrae1997personality}, suggesting that the fundamental dimensions along which people perceive and characterize individual differences may exhibit substantial cross-cultural consistency. 

Following the lexical tradition, Peabody~\cite{peabody1987selecting} identified a representative set of trait adjectives that captured the semantic domain of personality description in natural language. Drawing on a pool of 571 English trait terms, he developed 57 bipolar scales consisting of opposite trait-adjectives, such as forceful-submissive, warm-cold, moral-immoral, to provide broad coverage of personality traits. These representative trait adjectives were subsequently widely adopted in research examining how ordinary people use personality descriptors to characterize different social groups and how such trait attributions reflect broader social representations and underlying stereotypes~\cite{dorison2025rationality,charlesworth2021gender,charlesworth2022historical,charlesworth2023identifying}. In the present study, we adopt Peabody's taxonomy to systematically quantify the personality traits that users attribute to general-purpose LLMs~\cite{peabody1987selecting}. This choice is motivated by two considerations: First, this taxonomy has been viewed as one of the most comprehensive sample spaces of trait concepts within in lexical tradition~\cite{charlesworth2021gender}. Second, it focused on perceived similarities among the meanings of trait adjectives themselves, rather than on the latent structure of individual differences among people, as in frameworks such as the Big-Five model~\cite{goldberg1993structure}. This distinction is important for our study because we do not assume that LLMs possess human-like personalities or that differences among models necessarily conform to the personality structure observed in humans. Instead, we examine how users draw on existing vocabulary of personality to characterize and evaluate LLMs, and whether trait terms that share semantic meaning cohere into higher-order structure of perceived LLM personality. 

\subsection{A Turn to AI Personality}
Recent advances in AI and LLMs, particularly their increasingly human-like ways of thinking, acting, and expressing, have brought questions of personality into HCI research, giving rise to two primary lines of inquiry. One thread of research treats personality as something that can be deliberately synthesized and engineered through prompting and system design. By configuring AI-powered chatbots to exhibit particular personality traits, researchers have examined how these designed persona shape the process and outcomes of human-AI interactions across different use contexts. For example, an early research by Zhou et al~\cite{zhou2019trusting} designed two AI interviewers with distinct personalities and deployed them in a series of real-world interview contexts to engage with users. The findings showed that users were more willing to confide in and listen to an AI interviewer with a serious, assertive personality, particularly in high-stakes job interviews. More recent studies have further shown that users can readily perceive personality traits imbued into the AI chatbots through conversational cues, and that these traits influenced users' level of engagement~\cite{volkel2022user}, as well as broader perceptions of the AI chatbots, including its credibility~\cite{byeon2026understanding}, intelligence, anthropomorphism, and likability~\cite{rahman2026vibe}. AI personality has also been found to influence users' evaluation of the interaction as enjoyable and their intentions to adopt the system~\cite{rahman2026vibe}. Beyond the effects of AI personality alone, personality alignment between users and AI chatbots has also been found to shape users' perceptions and trust~\cite{rahman2026vibe,eder2026effects}. Extending this line of work, Li et al~\cite{li2026privacy} found that AI personality is not only recognizable to users but can also shape how users perceive themselves. Specifically, users' self-concepts became increasingly aligned with the AI's measured personality traits over the course of interaction, with longer conversations producing stronger alignment and, ultimately, greater homogeneity in self-concepts among different users. 

A parallel line of work treats personality as a property of AI systems that can be assessed using established psychometric frameworks from personality psychology. This approach has been applied particularly to general-purpose LLMs, such as ChatGPT and Claude. Two reasons may help explain why these systems have become prominent objects of investigation. Theoretically, personality traits differ from many other attributes in that they are intended to capture relatively enduring patterns of thoughts, feelings, and behaviors~\cite{roberts2009back}. As such, personality profiles are meaningful not merely as descriptive labels, but because they are expected to manifest in recurring behavioral cues and tendencies that are broadly congruent with the underlying traits. Methodologically, the inferential nature of personality means that it cannot be directly observed; rather, latent traits must be inferred from their observable manifestations in overt or covert behavioral cues. In human personality research, language and communicative behavior constitute particularly important sources of such evidence, as they provide recurring traces through which the underlying patterns that characterize an individual can be assessed. 

This makes general-purpose LLMs a particularly relevant context, as their primary mode of interaction is language, and their conversational behavior can be repeatedly observed across a broad range of prompts, tasks and interaction contexts. Such repeated observations create a rich behavioral record through which researchers can examine whether recurring patterns emerge, and whether those patterns can be meaningfully quantified using established personality frameworks. An early work by Miotto et al~\cite{miotto2022gpt} assessed GPT-3's personality using the HEXACO framework and found that the model responded to the personality inventory with a relatively high degree of consistency, suggesting the presence of a stable personality profile under a given temperature setting. Likewise, Jiang et al~\cite{jiang2024personallm} provided evidence that GPT-3.5 and GPT-4 can dutifully generated content consistent with their assigned traits and the linguistic patterns emerging in their story-writing were found to be more strongly representative of the corresponding personality traits than those observed in a human writing corpus. Later work by Serapio-García et al~\cite{serapio2025psychometric} assessed the Big-Five traits of 18 LLMs and found that medium and large instruction-fine-tuned models tend to reproduce human-like personality structures in ways that are both valid and reliable. Extending this line of inquiry, Zheng et al~\cite{zheng2025lmlpa} developed LMLPA, a system adapted from the Big-Five Inventory to better reflect the operational nature of LLMs and assess their linguistic personalities of LLMs. 

These two emerging lines of work have advanced empirical understanding of AI personality primarily by treating personality as a property to be infused into or inferred from the AI system itself. Yet, what remains unclear is the perception and evaluation of AI personality that are salient to users who engage with a variety of machine behaviors in repeated interactions in everyday use contexts. Rather than being prompted to evaluate predefined traits, users may spontaneously interpret recurring conversational behaviors as signs of an underlying personality of the LLM, and use these inferences to make sense of and evaluate its behavior. These naturally occurring attributions and evaluations therefore capture AI personality not only as something expressed by the model, but also as something socially perceived and construed from user experiences in human-AI interactions. 

\subsection{User Perceptions of AI Personality}
To develop a user-centered model of perceived AI personality, Völkel et al~\cite{volkel2022user} combined personality descriptors elicited through a free-description task with users and a text analysis of 30,000 online reviews of speech-based conversational agents. This process yielded 349 trait adjectives described by users to characterize speech-based conversational agent, Through exploratory factor analyses, the authors further identified ten personality dimensions such as confrontational, dysfunctional and serviceable, that captured personality characteristics attributed to these assistance agents. This approach was later extended by~\cite{kovavcevic2024personality}, who sought to develop a personality structure for GPT-3. In their study, persona information was manipulated through both text descriptions and visual representations. Drawing on user-reported descriptors, GPT-3 was found to be considered as decent, engaging, and serviceable. Importantly, the perceived personality of GPT-3 was independent of the persona it assumed, pointing to a disconnect between personality assigned to the AI system and perceived by its users. 

These empirical works are exceptional in approaching AI personality from users' perspectives, yet several important limitations remain. First, both studies examined conversational agents or LLMs at relatively early stages of technological development, when the range and richness of personality-like behaviors that these systems could exhibit were substantially more constrained. As contemporary general-purpose LLMs have become more capable, socially responsive, and widely deployed across diverse contexts, new and highly salient behavioral tendencies have emerged. Sycophancy, for example, became a prominent concern surrounding GPT-4o, with OpenAI itself describing a 2025 model update as overly flattering and agreeable, and subsequently rolling the update back~\cite{openai2025sycophancy}. These developments suggest that the perceived personality space of contemporary LLMs may encompass traits that were less salient or even absent in earlier generations of these systems. Moreover, different general-purpose LLMs are often used in different contexts and may elicit distinct trait descriptors from users, making findings based on a single LLM difficult to generalize across the broader LLM families. Second, both studies derived their personality descriptors from relatively small sample of users interacting with the AI chatbots for a relatively short time. On one hand, such lab-based research may face limitations in ecological validity, as users' retrospective self-reports of AI personality can be shaped by the experimental context and may fail to capture perceptions that emerge in naturalistic interactions. On the other hand, the relatively limited sample sizes used in these studies may constrain the repertoire of personality traits that can be identified, particularly less common or context-dependent traits that are less likely to surface in small samples. 

Third, neither of these studies considered the evaluative dimension of trait attribution. Personality traits are not neutral descriptors; they are often closely tied to judgments about whether an entity is socially desirable, likable, competent, or otherwise positively or negatively regarded. A long tradition of research on social perception has shown that representations of social groups are systematically associated with personality traits carrying distinct evaluative valences. For example, Charlesworth et al~\cite{charlesworth2022historical} found that, across 200 years of textual representations in Google Books, groups such as Poor, Black, Hispanic, and Irish people were disproportionately associated with negatively valenced traits such as cruel, deceitful, helpless, and weak, illustrating how trait language can encode and reproduce broader social stereotypes and evaluative biases. Therefore, examining which traits users attribute to LLMs is only one aspect of understanding perceived AI personality, it is equally important to examine how those traits are evaluated, because the same descriptive trait space may carry very different social or cultural meanings, which may shape users' broader attitudes toward and relationships with AI systems. Lastly, users’ perceptions of LLM personality may be in constant transition as they become increasingly familiar with these novel types of agents \cite{kovavcevic2024personality}. This possibility calls for a longitudinal view of both the attribution and evaluation of LLM traits. Characteristics that were initially salient or positively evaluated during the early adoption of LLMs may become less distinctive or even negatively evaluated as users gain experience with these systems and develop more calibrated expectations about how they should behave. A longitudinal perspective is therefore important for tracing how the salience, interpretation, and evaluative meanings of perceived LLM traits evolve and shift over time. 

To address these gaps in understanding perceived LLM personality from a user perspective, we seek to answer the following four research questions: 

\begin{itemize}
    \item RQ1: What personality traits are most salient in users' perceptions of general-purpose LLMs overall and of individual models, and which traits most strongly differentiate ChatGPT, Claude, and Gemini? 
    \item RQ2: What relative personality profiles characterize general-purpose LLMs overall and of individual models along higher-order bipolar trait dimensions?
    \item RQ3: How are the personality traits attributed to general-purpose LLMs evaluated in terms of valence?
    \item RQ4: How do users' trait attributions and evaluations of general-purpose LLMs change over time? 
    
\end{itemize}

\section{Method}
To address these research questions, we draw on the lexical approach to personality and conduct a computational analysis to examine how general-purpose LLMs are socially characterized in naturally occurring online discourse. Specifically, we analyze public Reddit posts surrounding three widely used consumer-facing LLM systems--ChatGPT, Claude, and Gemini--and examine the personality traits and evaluative meanings that become semantically associated with these systems in user discourse.

\subsection{Data Collection and Corpus Construction}
Among social media platforms, Reddit has become a prominent venue for communities centered on emerging technologies and has consequently been widely used in prior research examining users' experiences with and perceptions of general-purpose LLMs and other conversational AI systems (e.g.,~\cite{jung2025ve,ng2022exploring,yuan2026mental,namvarpour2026understanding,shen2026ai,li2024finding}. ) Such naturally occurring discourse provides an opportunity to examine how users describe and evaluate AI systems outside experimentally elicited settings. Following this line of HCI research, we considered Reddit an appropriate setting for studying socially constructed representations of LLMs.

We focused on ChatGPT, Claude, and Gemini, three widely accessible, consumer-facing, general-purpose LLM systems designed to support a broad range of everyday activities. For each system, we selected the largest Reddit community organized around that product:~\textit{r/ChatGPT},~\textit{r/ClaudeAI}, and~\textit{r/GeminiAI}. We collected data using Arctic Shift, a community-maintained archive that provides programmatic access to historical Reddit data~\footnote{https://github.com/ArthurHeitmann/arctic\_shift}. We used Arctic Shift rather than Reddit's official API because our analysis required historical coverage of community discourse, following recent HCI studies that have similarly relied on Arctic Shift for retrospective Reddit data collection~\cite{song2026good,he2026conflicting}. We retrieved all publicly available posts from each community from its inception through the end of our data collection period in July 2026.

The resulting raw corpus contained 716,596 posts contributed by 343,572 unique recorded authors. Of these, 534,601 posts originated from~\textit{r/ChatGPT}, 130,312 from~\textit{r/ClaudeAI}, and 51,683 from~\textit{r/GeminiAI}. The observed corpus spanned December 1, 2022 through July 28, 2026. Table~\ref{tab:dataset} summarizes the number of user posts collected from each community, the timeframe covered by the data, and the number of unique anonymized users represented in the dataset.  

\begin{table}
    \centering
    \begin{tabular}{|l|c|c|c|c|}\hline
          Community & Raw posts & Analyzed posts & Unique authors & Timeframe \\\hline
          r/ChatGPT & 534,601 & 487,105 & 259,444 & 2022.12--2026.07 \\\hline
          r/ClaudeAI & 130,312 & 112,812 & 73,540 & 2023.01--2026.07 \\\hline
          r/GeminiAI & 51,683 & 45,604 & 30,952 & 2023.05--2026.07 \\\hline
          Total & 716,596 & 645,521 & 343,572 & 2022.12--2026.07 \\\hline
    \end{tabular}
    \caption{Overview of dataset}
    \label{tab:dataset}
\end{table}

Before including the textual data (i.e. individual user posts) in the formal analysis, we merged each post's title and self-text and applied filters to remove empty, extremely short, or structurally non-substantive content. After filtering, 645,521 posts remained for analysis. We then normalized the text by lowercasing, removing URLs and non-lexical characters, and standardizing multiword target and trait expressions. Text was tokenized and lemmatized using spaCy's English-language pipeline. We retained stopwords, including negation terms such as~\textit{not},~\textit{no}, and~\textit{never}, because these words can alter the semantic contexts surrounding personality descriptions.

\subsection{Word Embedding Analysis}
Advances in natural language processing have made word embeddings a widely used approach for examining semantic associations in large text corpora~\cite{iordan2022context}. Word embedding models represent lexical items as vectors in a high-dimensional semantic space, where the relative positions of vectors encode patterns of contextual usage. An LLM reference such as~\textit{ChatGPT} and a personality descriptor such as~\textit{competent} can each be represented as vectors, and the association between them can be quantified through their cosine similarity. 

This approach is particularly useful for examining social and cultural representations embedded in language. Prior research has used word embeddings to investigate stereotypes and social roles associated with different demographic and social groups~\cite{sun2022pretty}, moral framings of mental health~\cite{mittal2023moral}, cross-cultural perceptions of conversational agents~\cite{liu2024understanding}, and the evolution of semantic polarization~\cite{ding2023same}, drawing on diverse sources including books, greeting cards, broadcast media, and social media. Following this tradition, we use word embeddings to characterize the personality-related meanings that become associated with LLMs in naturally occurring Reddit discourse~\cite{mittal2023moral,sun2022pretty,ding2023same}. Our analysis proceeded in five steps: 1) constructing word lists to represent LLM targets 2) curating personality trait inventory; 3) training word embedding models and estimating LLM-trait associations; 4) analyzing bipolar personality dimensions; and 5) evaluating the valence of personality traits. 

\subsubsection{Representing LLM Targets}
To represent the focal branded LLMs in the embedding space, we first constructed a researcher-reviewed lexicon capturing common names, model variants, and other lexical expressions referring to ChatGPT, Claude, and Gemini. The final branded-target lexicon contained 97 expressions: 31 associated with ChatGPT, 34 with Claude, and 32 with Gemini. These included product and brand names (e.g.,~\textit{ChatGPT},~\textit{Claude}, and~\textit{Gemini}), model-specific expressions (e.g.,\textit{GPT-4} and~\textit{Gemini 2.5 Pro}), and model generation and series names (e.g.,~\textit{Sonnet}, and~\textit{Opus}). Expressions associated with each of the three branded LLMs were normalized to~\verb|target_chatgpt|,~\verb|target_claude|, or~\verb|target_gemini|, respectively. 

We also constructed a generic LLM target to capture references to LLMs as a technological category rather than to specific branded LLMs. Four expressions--~\textit{LLM},~\textit{LLMs},~\textit{large language model}, and~\textit{large language models}--were normalized to a single canonical token,~\verb|target_llm_generic|. Broader terms such as~\textit{AI},~\textit{artificial intelligence}, and~\textit{chatbot} were excluded because their referents are not exclusive to LLMs. The resulting corpus thus distinguished four semantic targets: three branded LLMs (\textit{ChatGPT},~\textit{Claude},~\textit{Gemini}) and one generic technological category~\textit{LLMs}. Following normalization, the corpus contained 368,305 mentions of ChatGPT, 116,278 of Claude, 58,211 of Gemini, and 17,291 generic references to LLMs. Rather than treating generic LLM references as a separate analytical target, we combined them with mentions of the three branded LLMs to construct an aggregate semantic representation of LLM perceptions, hereafter referred to as~\textit{LLM (Overall)}.  

\subsubsection{Curating Personality Trait Inventory}
\label{subsec:method_bipolar}

To construct a theoretically grounded vocabulary of personality descriptors, we drew on Peabody's~\cite{peabody1987selecting} psycholexical framework of personality traits in natural language. This framework was selected for two reasons. First, it offers extensive and fine-grained lexical coverage of personality traits, enabling us to examine specific traits associated with LLMs beyond broad personality dimensions. Second, it organizes personality adjectives into 57 bipolar personality scales, each anchored by contrasting personality characteristics. This bipolar structure allows us to assess whether the relative semantic proximity of LLM targets to opposing poles of each personality scale, thereby capturing the direction of personality associations in public discourse.  

From the 57 original bipolar scales, we extracted all descriptors associated with both poles, retaining their scale membership when a descriptor appeared in multiple scales. Lexical normalization and word-level de-duplication yielded 462 unique personality descriptors. TO ensure their suitability for analyzing Reddit discourse, we conducted a corpus-based lexical screening procedure assessing adjective-use frequency, part-of-speech distributions, and contextual meanings. Descriptors with very low frequency, predominantly non-adjective usage, or semantic ambiguity were identified through this procedure, with ambiguous cases subjected to further research review. This screening process yielded a final inventory of 150 personality descriptors, which remained fixed across subsequent individual-trait analyses and temporal comparisons. 

For the bipolar-scale analysis, we adopted a separate lexical eligibility procedure, as adequate representation of both poles sometimes required including descriptors that were too infrequent to support reliable individual-trait interpretation. Accordingly, descriptors contributing to bipolar scales were not restricted to the primary inventory of 150 traits. Scales were retained only when both poles had sufficient lexical representation in the corpus and their intended semantic opposition was preserved in the learned embedding space. This procedure yielded 22 of the original 57 scales for the primary bipolar analysis. Detailed procedures for descriptor construction and screening, including frequency thresholds, contextual review, lexical coverage, and semantic validation of bipolar scales, are provided in Appendices A and B. 

\subsubsection{Training Word Embedding Models and Estimating LLM-Trait Associations}
We trained Word2Vec models on the pooled Reddit corpus to represent ChatGPT, Claude, Gemini, and generic LLM references, and personality descriptors within a shared semantic space. To quantify the strength of personality associations, we calculated the cosine similarity between the embedding vectors of each target and each personality descriptor. For example, the association between~\textit{Claude} and the personality trait~\textit{competent} was operationalized as the cosine of the angle between their respective embedding vectors. Cosine similarity ranges from $-1$ to $1$, with higher values indicating greater distributional similarity in the linguistic contexts in which the two expressions occur. The procedure was applied to all eligible personality descriptor across the four base semantic targets--ChatGPT, Claude, Gemini, and generic LLM references-—producing a personality association profile for each target.

In addition to the three brand-specific profiles, we constructed an aggregate profile,~\textit{LLM (Overall)} profile, to characterize personality associations across LLM-related discourse. Within each embedding model, the aggregate association score for each trait was computed as the unweighted mean of its raw cosine similarities with the four base targets. This approach assigned equal weight to each target regardless of its frequency in the corpus. The aggregate profile was therefore derived at the association-score level rather than from a separate embedding vector. 

To identify personality traits that distinctively characterized each branded LLM relative to other branded LLM or LLMs(Overall), we calculated trait-level differences in association scores between pairs of targets. Positive values indicated stronger associations with the focal target, whereas negative values indicated stronger associations with the comparison target. We then ranked personality descriptors by the magnitude and direction of these differences to identify the traits that most strongly differentiated the two targets. 

To account for stochastic variation in Word2Vec training, we independently trained three embedding models on the same corpus using identical hyperparameters but different random seeds. All target-trait cosine similarities, including the aggregate association scores were calculated separately within each embedding model. The resulting scores were averaged across the three runs to obtain the final trait-association estimates, reducing their dependence on any single random initialization. 

\subsubsection{Analyzing Bipolar Personality Dimensions}
\label{subsec:method_bipolar}
Beyond individual personality descriptors, we examined personality associations at the level of Peabody's bipolar trait scales~\cite{peabody1987selecting}. Whereas individual-trait analyses captures association with specific descriptors, bipolar scales organize semantically related descriptors into opposing poles, allowing us to characterize ChatGPT, Claude, Gemini, and LLM (Overall) along broader personality contrasts. To quantify their relative positioning on each scale, we employed the Single-Category Word Embedding Association Test (S-WEAT), which measures the relative semantic association of a single target with two opposing sets of attributes \cite{kurdi2019relationship}. By standardizing the difference in mean association strength between the two poles against the dispersion of associations across their constituent descriptors, S-WEAT yielded a standardized effect-size measure that facilitate comparisons across bipolar personality scales. 

For each retained bipolar scale $k$, base LLM target $m \in \{\text{generic LLM}, \text{ChatGPT}, \text{Claude}, \text{Gemini}\}$, and embedding model trained with random seed $s$, we calculated the S-WEAT effect size as

\begin{equation}
D_{mks}
=
\frac{
\frac{1}{|L_k|}
\sum_{t \in L_k}
\cos(\mathbf{v}_{m,s}, \mathbf{v}_{t,s})
-
\frac{1}{|R_k|}
\sum_{t \in R_k}
\cos(\mathbf{v}_{m,s}, \mathbf{v}_{t,s})
}{
\operatorname{SD}
\left(
\left\{
\cos(\mathbf{v}_{m,s}, \mathbf{v}_{t,s})
:
t \in L_k \cup R_k
\right\}
\right)
},
\end{equation}

where $L_k$ and $R_k$ denote the sets of eligible personality descriptors associated with the two opposing poles of scale $k$, respectively, and $\mathbf{v}_{m,s}$ and $\mathbf{v}_{t,s}$ denote the embedding vectors of target $m$ and personality descriptor $t$ in the embedding model trained with random seed $s$. Positive $D$ scores indicate stronger relative semantic associations with the left pole, whereas negative scores indicate stronger relative associations with the right pole. Larger absolute values indicate greater differentiation between the two pole associations. 

Consistent with the individual-trait analysis, the LLM (Overall) score was constructed at the association-score level rather than from a separate embedding vector. Specifically, for each bipolar scale and random seed, we calculated the S-WEAT scores independently for the four base semantic targets and then computed their unweighted mean: 

\begin{equation}
D_{\mathrm{Overall},k,s}
=
\frac{1}{4}
\left(
D_{\mathrm{Generic},k,s}
+
D_{\mathrm{ChatGPT},k,s}
+
D_{\mathrm{Claude},k,s}
+
D_{\mathrm{Gemini},k,s}
\right).
\end{equation}

\subsubsection{Evaluating Semantic Valence}
\label{sub:valence_evaluation}
To characterize the evaluative connotations of personality descriptors, we adopted the sets of 25 positive and 25 negative valence words established in prior research~\cite{kurdi2019relationship}. Before applying this measure, we assessed whether the intended positive--negative semantic distinction was preserved in our Reddit-trained embedding space using a leave-one-out polarity recovery procedure~\cite{lucy-etal-2022-discovering}. Detailed validation procedures and results are reported in Appendix C. 

We then applied the S-WEAT procedure described above, treating each personality descriptor as the focal target and replacing the opposing trait poles with the positive and negative valence word sets. Positive values indicated stronger relative semantic associations with positive evaluative language, whereas negative scores indicated stronger relative associations with negative evaluative language. Valence scores were computed independently within each of the three Word2Vec models and subsequently averaged across random seeds to obtain the final triat-level valence estimates.  

\subsection{Temporal Analysis}
To examine temporal shifts in LLM-related semantic associations, we partitioned the corpus into four annual periods: 2023, 2024, 2025, and 2026 year-to-date (January 1 to July 28, 2026). Posts from December 2022 were included in the full-corpus analysis but excluded from the temporal analysis because they represented only a partial observation period following the launch of ChatGPT.

For each period, we independently trained three Word2Vec models, following the same preprocessing procedures, model specifications, and random seeds as in the full-corpus analysis, yielding a total of 12 period-specific embedding models. Because independently trained Word2Vec spaces have arbitrary coordinate orientations, their raw embedding vectors are not directly comparable across periods without alignment. Rather than comparing embedding vectors across periods, we computed all semantic association and valence scores separately within each period-specific embedding space, using consistent target definitions, the fixed inventory of 150 personality descriptors, and the same valence lexicon. This approach enabled temporal comparisons of semantic associations based on within-space measures without requiring explicit alignment of the embedding spaces. 

To examine temporal shifts in personality associations, we first calculated the raw cosine similarity $A_{m,t,y,s}$ between target $m$ and personality trait $t$ in the embedding model trained for year $y$ with random seed $s$. To facilitate comparisons of relative trait salience across annual embedding spaces, we standardized the association scores across the fixed inventory of 150 personality descriptors separately for each target, year, and random seed: 

\begin{equation}
Z_{m,t,y,s}
=
\frac{
A_{m,t,y,s} - \mu_{m,y,s}
}{
\sigma_{m,y,s}
},
\end{equation}

where $\mu_{m,y,s}$ and $\sigma_{m,y,s}$ denote the mean and standard deviation, respectively, of target $m$'s cosine similarities with the 150 personality descriptors in the embedding model trained for year $y$ with random seed $s$. This standardization preserves the within-model ordering of traits while expressing each trait's association strength relative to the target's annual distribution of personality associations. The standardized scores were subsequently averaged across the three random seeds to obtain the final annual estimates of relative trait salience used for temporal comparisons and rankings.

The 2023 target-level analyses were restricted to ChatGPT, whereas Claude, Gemini, and generic LLM references were included from 2024 onward. Accordingly, the LLM (Overall) profile was constructed only for 2024--2026. For each of these years, the aggregate profile was obtained by computing the unweighted mean of the standardized trait-association scores across the four base semantic targets within each embedding model and subsequently averaging across the three random seeds. 

To examine temporal shifts in evaluative connotations of personality descriptors, we applied the S-WEAT valence procedure described in~\ref{sub:valence_evaluation} to each annual embedding space, retaining the same personality inventory and valence lexicon across periods. Trait-level valence scores were computed independently within each of the three embedding models for each year and then averaged across random seeds, consistent with the full-corpus analysis. 

\subsection{Ethical Statement}
This study was determined by the first author's institution to constitute non-human-subjects research and was therefore exempt from IRB review. Nevertheless, recognizing that public availability does not eliminate potential concerns associated with large-scale analysis of user-generated content, we adopted stringent procedures to protect user privacy and minimize potential risks of re-identification or unintended exposure. Specifically, all data were stored and processed on a secure server with access restricted to the research team. We retained only the information necessary for analysis and excluded direct identifiers wherever they were not analytically required. In reporting our findings, we do not reproduce usernames, post identifiers, direct links, or verbatim content that could be searched and traced back to the original posts. All results are reported in aggregate form, with user-level content used only for computational analysis rather than for individual identification.  

\section{Results}
We organize the results around four RQs. First, which personality traits are most salient in users’ perceptions of LLMs overall and of ChatGPT, Claude, and Gemini specifically, and which traits most clearly differentiate these models? Second, how are LLMs overall and each branded LLM positioned along higher-order bipolar personality dimensions, and what distinctive personality profiles emerge from these contrasts? Third, what evaluative connotations are associated with the personality traits attributed to LLMs? Fourth, how do personality trait attribution and their evaluative connotations evolve over time?

\subsection{Salient Perceived Personality and Cross-LLM Differences}
\label{subsec:trait-attribution}
Within a 10-token window surrounding explicit LLM mentions, we identified 357 of the 462 Peabody-derived personality descriptors (77.3\%), indicating that a broad range of natural language personality vocabulary is present in LLM-related discourse. As shown in Table~\ref{tab:llm_top_traits}, the ten traits most strongly associated with~\textit{LLM (Overall)} were~\textit{reliable},~\textit{creative},~\textit{able},~\textit{curious},~\textit{smart},~\textit{inconsistent},~\textit{helpful},~\textit{honest},~\textit{stupid}, and~\textit{lazy}. Seven of these traits---\textit{reliable},~\textit{creative},~\textit{able},~\textit{inconsistent},~\textit{smart}, ~\textit{helpful}, and~\textit{honest}---also ranked among the most salient descriptors for all three branded LLMs. This substantial overlap suggests a shared core of perceived personality characteristics across LLMs, despite differences between individual systems. 

Among these shared descriptors, several fall within Peabody's~\cite{peabody1987selecting} broader dimension of \textbf{Intelligence and Ability}, including~\textit{smart},~\textit{creative}, and~\textit{able}. The prominence of these traits suggests that users' descriptions of LLMs are strongly anchored in judgments of competence. At the same time, traits such as~\textit{reliable} and~\textit{inconsistent} point to concerns with dependability and behavioral stability. Users attend not only to whether an LLM can perform well, but also to whether it can do so consistently. Other shared descriptors extend this evaluative schema beyond competence and consistency.~\textit{Helpful} relates to whether the system can remain responsive to users' needs and goals, while~\textit{honest} invokes broader expectations of trustworthiness and integrity. These qualities suggest that users evaluate LLMs not simply as capable tools, but as social actors to whom they ascribe moral and social values. 

\begin{table}[t]
    \centering
    \small
    \setlength{\tabcolsep}{4pt}
    \renewcommand{\arraystretch}{1.12}

    % Panel A
    \begin{tabularx}{\linewidth}{
        @{}c
        >{\raggedright\arraybackslash}X r r
        >{\raggedright\arraybackslash}X r r@{}
    }
        \toprule
        & \multicolumn{3}{c}{\textbf{LLM (Overall)}}
        & \multicolumn{3}{c}{\textbf{ChatGPT}} \\
        \cmidrule(lr){2-4}
        \cmidrule(lr){5-7}
        Rank & Trait & Assoc. & Freq.
             & Trait & Assoc. & Freq. \\
        \midrule
        1  & Reliable     & 0.447 & 2,169
           & Creative     & 0.493 & 6,316 \\
        2  & Creative     & 0.444 & 6,316
           & Able         & 0.481 & 18,838 \\
        3  & Able         & 0.439 & 18,838
           & Stupid       & 0.466 & 4,142 \\
        4  & Curious      & 0.426 & 10,321
           & Inconsistent & 0.465 & 604 \\
        5  & Smart        & 0.424 & 4,951
           & Reliable     & 0.462 & 2,169 \\
        6  & Inconsistent & 0.423 & 604
           & Smart        & 0.461 & 4,951 \\
        7  & Helpful      & 0.421 & 5,102
           & Helpful      & 0.446 & 5,102 \\
        8  & Honest       & 0.416 & 3,418
           & Honest       & 0.434 & 3,418 \\
        9  & Stupid       & 0.404 & 4,142
           & Curious      & 0.434 & 10,321 \\
        10 & Lazy         & 0.404 & 1,935
           & Consistent   & 0.431 & 2,289 \\
        \bottomrule
    \end{tabularx}

    \vspace{1em}

    % Panel B
    \begin{tabularx}{\linewidth}{
        @{}c
        >{\raggedright\arraybackslash}X r r
        >{\raggedright\arraybackslash}X r r@{}
    }
        \toprule
        & \multicolumn{3}{c}{\textbf{Claude}}
        & \multicolumn{3}{c}{\textbf{Gemini}} \\
        \cmidrule(lr){2-4}
        \cmidrule(lr){5-7}
        Rank & Trait & Assoc. & Freq.
             & Trait & Assoc. & Freq. \\
        \midrule
        1  & Able         & 0.448 & 18,838
           & Inconsistent & 0.423 & 604 \\
        2  & Curious      & 0.446 & 10,321
           & Able         & 0.421 & 18,838 \\
        3  & Reliable     & 0.444 & 2,169
           & Creative     & 0.418 & 6,316 \\
        4  & Persistent   & 0.442 & 1,342
           & Competitive  & 0.411 & 464 \\
        5  & Honest       & 0.439 & 3,418
           & Reliable     & 0.409 & 2,169 \\
        6  & Creative     & 0.430 & 6,316
           & Lazy         & 0.407 & 1,935 \\
        7  & Inconsistent & 0.424 & 604
           & Stupid       & 0.405 & 4,142 \\
        8  & Smart        & 0.419 & 4,951
           & Honest       & 0.404 & 3,418 \\
        9  & Helpful      & 0.414 & 5,102
           & Helpful      & 0.404 & 5,102 \\
        10 & Lazy         & 0.399 & 1,935
           & Smart        & 0.401 & 4,951 \\
        \bottomrule
    \end{tabularx}

    \caption{Top personality traits associated with LLMs 
    overall and with ChatGPT, Claude, and Gemini.}
    \label{tab:llm_top_traits}
\end{table}

However, this shared schema does not offset differences in how users perceive individual LLMs. Table \ref{tab:trait_relative_association} shows the top ten traits that mostly differentiate each branded LLM from another system and from the LLM (Overall) profile. These relative associations reveal considerably greater model-specific differentiation than the absolute trait rankings. Importantly, these descriptors should be interpreted comparatively: a trait appearing for ChatGPT vs.(Gemini), for example, indicates that it is more strongly associated with ChatGPT than with Gemini, rather than that it is uniquely associated with ChatGPT. 

ChatGPT exhibited the most socially and affectively expressive personality profile among the three LLMs. Across pairwise comparisons, it was repeatedly distinguished by traits such as~\textit{cheerful},~\textit{candid},~\textit{causal},~\textit{informal},~\textit{depressed},~\textit{shy}, and~\textit{arrogant}, suggesting a comparatively vivid and emotionally nuanced perceived social persona. Beyond these social and affective characteristics, ChatGPT was also more strongly associated with~\textit{rational} and~\textit{steady} relative to Gemini, and with~\textit{satisfied} and~\textit{cheerful} relative to Claude.  

Gemini exhibited a distinctive personality profile marked by competitiveness and more critical evaluative associations. Its recurrent distinguishing descriptors included~\textit{competitive},~\textit{biased},~\textit{harsh},~\textit{stubborn},~\textit{unrealistic}, and~\textit{clumsy}. These unfavorable associations coexisted with more favorable descriptors such as~\textit{brilliant},~\textit{thorough}, and~\textit{ambitious}. Gemini's comparative profile was thus characterized less by warmth and sociability than by competitiveness, ambition, and perceived shortcomings in judgment and performance. Notably,~\textit{biased} and~\textit{competitive} emerged as the two strongest distinguishing traits in comparisons with ChatGPT and Claude, underscoring their centrality to Gemini's perceived personality.  

Lastly, Claude showed a distinctive combination of engagement, persistence, and vigilance. Across all the three comparisons, its most recurrent distinguishing descriptors were~\textit{nervous},~\textit{persistent},~\textit{active}, and~\textit{worried}, with~\textit{suspicious},~\textit{curious},~\textit{organized},~\textit{practical},~\textit{independent},~\textit{ethical},~\textit{calm} emerged in particular contrasts. Relative to ChatGPT and Gemini, Claude thus seemed to be more watchful, persistent and behaviorally regulated. The coexistence of~\textit{nervous}/\textit{worried}/\textit{anxious} with~\textit{steady}/\textit{calm}/\textit{organized} is interesting, pointing to a form of vigilant attentiveness. Among the three, Claude was also the only model to be distinctly associated with the explicitly normative descriptor~\textit{ethical}, adding a moral dimension to its perceived profile. 

\begin{table}[t]
    \centering
    \small
    \setlength{\tabcolsep}{3.5pt}
    \renewcommand{\arraystretch}{1.2}
    \begin{tabularx}{\linewidth}{@{}l>{\raggedright\arraybackslash}X@{}}
        \toprule
        \textbf{LLM A (vs. LLM B)} & 
        \textbf{Top 10 traits: Relative association} \\
        \midrule
        ChatGPT (vs. Gemini) & Serious, Artificial, Informal, Casual, Active, Anxious, Rational, Severe, Depressed, Steady \\
        ChatGPT (vs. Claude) & Satisfied, Stubborn, Shy, Lifeless, Cheerful, Arrogant, Candid, Unrealistic, Realistic, Original \\
        ChatGPT (vs. Overall) & Cheerful, Depressed, Candid, Original, Arrogant, Casual, Stupid, Shy, Severe, Serious \\
        \midrule
        Gemini (vs. ChatGPT) & Biased, Competitive, Harsh, Bright, Thorough, Clumsy, Inefficient, Brilliant, Ambitious, Unrealistic \\
        Gemini (vs. Claude) & Competitive, Biased, Stubborn, Harsh, Unrealistic, Satisfied, Clumsy, Candid, Shy, Generous \\
        Gemini (vs. Overall) & Harsh, Competitive, Candid, Unrealistic, Biased, Generous, Stubborn, Clumsy, Shy, Satisfied \\
        \midrule
        Claude (vs. ChatGPT) & Nervous, Persistent, Suspicious, Active, Worried, Organized, Social, Independent, Practical, Ethical \\
        Claude (vs. Gemini) & Nervous, Active, Persistent, Artificial, Anxious, Social, Curious, Practical, Steady, Worried \\
        Claude (vs. Overall) & Nervous, Persistent, Active, Suspicious, Strict, Worried, Social, Calm, Anxious, Steady \\
        \bottomrule
    \end{tabularx}
    \caption{Top ten traits with stronger relative association to each focal LLM than to the comparison profile. Comparisons use within-seed standardized association profiles, averaged across three seeds, and are restricted to the 150 traits retained for primary individual-trait analysis.}
    \label{tab:trait_relative_association}
\end{table}

\subsection{Direction of LLM Personality Profile across Broader Personality Dimensions}
While individual personality descriptors offer a useful lens for identifying which characteristics are most salient in users' portrayals of LLMs, they provide limited insight into where a target LLM is positioned along a broader trait continuum. For example, RQ1 shows that traits such as~\textit{reliability} and~\textit{creativity} are salient in users' descriptions of LLMs, but it does not reveal whether ChatGPT or LLM (Overall) are positioned closer to the creative or uncreative end of the corresponding dimension. Peabody's work provides a more structured account by organizing individual trait adjectives into bipolar scales defined by opposing semantic poles~\cite{peabody1987selecting}. In our study, 22 of these scales met the eligibility criteria as described in~\ref{subsec:method_bipolar}. We further organized these scales with reference to the six broader factors identified in Peabody's analysis, allowing us to examine not only the direction of LLM trait perceptions along specific bipolar dimensions, but also how these perceptions are distributed across broader semantic structures of personality.  

\begin{figure}
    \centering
    \includegraphics[width=1\linewidth]{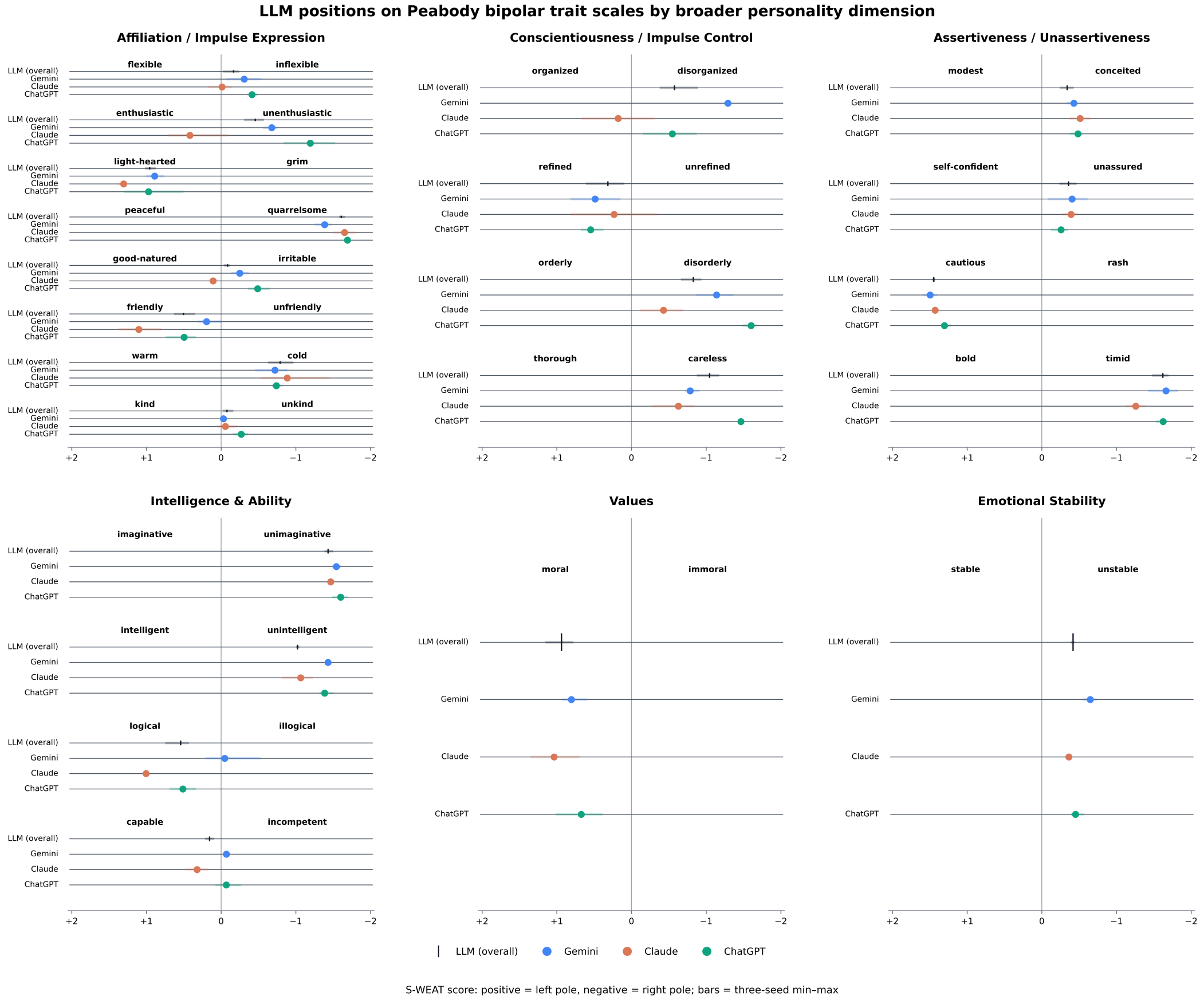}
    \caption{LLM's relative position on 22 bipolar trait scales grouped by six broader personality dimensions}
    \label{fig:bipolar_plot_s}
\end{figure}

\textbf{Affiliation/Impulse Expression} represents the social-affective character attributed to a target, capturing the extent to which it is perceived as socially affiliative and affectively expressive. As shown in Figure~\ref{fig:bipolar_plot_s}, both the LLM (Overall) and the three branded LLMs were positioned toward the less favorable poles of quarrelsome, cold, unkind, and inflexible, while also leaning toward the more favorable poles of light-hearted and friendly. Claude was particularly distinguished from the LLM (Overall) and the other two branded systems by its stronger positioning toward enthusiastic and good-natured, giving it the most favorable socio-affective profile among the three LLMs. This pattern aligns with the comparatively persistent and active characterization of Claude identified in~\ref{subsec:trait-attribution}. 

By contrast,~\textbf{Intelligence and Ability} captures how users construe an LLM's cognitive competence and functional capacity. Across the LLM (Overall) profile and all three branded systems, perceptions lean more toward logical and capable, yet simultaneously toward unintelligent and unimaginative. This mixed perception suggests that LLMs may be credited with producing reasoned and functionally useful outputs, while remaining less convinced of their deeper intellectual sophistication or genuine imaginative capacity. Put differently, users appear to distinguish between being able to perform competently and being perceived as truly intelligent or creative. 

Beyond the personality dimensions associated with warmth and competence,~\textbf{Conscientiousness/Impulse Control} concerns how disciplined, reliable, and organized a target is perceived to be in its conduct, whereas~\textbf{Assertiveness/Unassertiveness} captures how confidently and forcefully it presents itself. Together, these dimensions offer a window into the behavioral expression of LLM personality, revealing how perceived social and cognitive qualities are enacted through patterns of conduct and self-presentation. As shown in Figure~\ref{fig:bipolar_plot_s}, the LLM (Overall) profile and all three branded LLMs were consistently positioned toward the more unassertive poles, appearing closer to unassured, cautious, and timid. This pattern suggests that users tended to construe LLMs as comparatively restrained in how they present themselves. The only exception was the~\textit{modest-conceited} scale, on which all four profiles leaned toward conceited. This divergence pointed to a seemingly paradoxical LLM image in which restraint coexisted with overconfidence. One possible explanation is that these traits may reflect different facets of LLM self-presentation. LLMs may appear cautious and hesitant in taking stance or make strong commitments, but when they do provide an answer, they may present it in a more confident and even authoritative manner, leading to an impression of being conceited. 

As for~\textbf{Conscientiousness/Impulse Control}, most LLM profiles were positioned toward the poles of disorganized, disorderly, and careless, suggesting a broadly unfavorable perception of their behavioral organization and dependability. At the same time, all profiles leaned toward refined. This latter scale warrants some caution in interpretation: Peabody~\cite{peabody1987selecting} originally classified~\textit{refined-unrefined} under Culture, but did not identify a distinct Culture factor in the final factor analysis, with the scale instead aligning more closely with Conscientiousness. This suggests a distinction between surface polish and behavioral discipline in users' perceptions of LLMs. The systems may be seen as refined in how they formulate and present responses, while being regarded as less organized in how they behave across tasks and interactions. A similar pattern emerged in the~\textbf{Emotional Stability} dimension, where all LLM profiles were positioned toward the unstable pole of the~\textit{stable-unstable} scale. 

Lastly, across all LLM profiles, perceptions were consistently positioned toward the moral pole of the moral-immoral scale. This scale belongs to the~\textbf{Values} dimension, which captures the moral and normative character attributed to a target. This suggests that, despite the more mixed evaluations observed across other personality dimensions, LLMs were generally construed as embodying a favorable moral orientation rather than an immoral one. 

\subsection{User Evaluation of LLM Personality Traits}
RQ1 and RQ2 examine how users attribute personality traits to LLMs and how these systems are positioned relative to the bipolar trait dimensions in a broader semantic structure of personality. Our next question is how these attributed traits are evaluated when they appear in users' discourses of LLMs. In this part, we first examine how users evaluate the traits most strongly associated with LLMs, and then identify the trait descriptors that receive the most positive and most negative evaluations. This allows us to develop a more comprehensive understanding of the evaluative meanings attached to LLM personality perceptions. 

Table~\ref{tab:top_trait_valence} shows the valence of the top ten traits that are associated with the LLM (Overall) profile. A notable pattern was that users' evaluations of LLM-associated traits largely aligned with the traits' inherent evaluative valence. Traits that are conventionally positive, such as~\textit{reliable},~\textit{creative},~\textit{helpful}, and~\textit{honest}, were also evaluated positively when used to describe LLMs, whereas conventionally negative traits such as~\textit{stupid},~\textit{lazy}, and~\textit{inconsistent} were evaluated negatively. This suggests that users largely carry the normative meanings of personality language into their evaluations of AI systems. 

\begin{table}
    \centering
    \begin{tabular}{cccl}\toprule
         Rank&  Trait& Valence mean &Valence SD\\\midrule
         1&  Reliable&  0.5419427&0.03008942\\
         2&  Creative&  0.5404529&0.1147047\\
 3& Able& 0.49668531&0.04010388\\
 4& Curious& 0.3826061&0.06411227\\
 5& Smart& 0.3496988&0.1026864\\
 6& Inconsistent& -0.1300645&0.05426748\\
 7& Helpful& 0.5180094&0.07608573\\
 8& Honest& 0.3599168&0.02588988\\
 9& Stupid& -0.4811466&0.04694311\\
 10& Lazy& -0.3949837&0.1108698\\ \bottomrule
    \end{tabular}
    \caption{Valence of top 10 traits associated with LLM (Overall)}
    \label{tab:top_trait_valence}
\end{table}

While these traits are among those most strongly associated with LLMs, they are not necessarily the traits that receive the most positive or negative evaluations when they appear in LLM discourse. Table~\ref{tab:trait_evaluation} shows that, the most positively evaluated traits clustered around adaptability (e.g.,~\textit{flexible}), engagement and generativity (e.g.,~\textit{eager},~\textit{lively},~\textit{imaginative}, and~\textit{innovative}), and prosocial qualities (e.g.,~\textit{humble},~\textit{generous},~\textit{warm}). These patterns suggest that users particularly value LLMs that appear adaptable, engaged, creative, and socially considerate. By contrast, the most negatively evaluated traits spanned harshness and hostility (e.g.,~\textit{severe},~\textit{hostile}), failures of judgment and control (e.g.,~\textit{irrational},~\textit{reckless}), deficiencies in competence (e.g.,~\textit{incompetent},~\textit{inefficient}), and explicitly moralized qualities (e.g.,~\textit{unethical},~\textit{immoral}). This suggests that users react especially negatively when LLMs are perceived as socially abrasive, poorly regulated, ineffective, or morally objectionable. Collectively, the strongest evaluations appear to concern not simply whether an LLM is warm or competent, but how it conducts itself in interaction: whether it adapts flexibly, engages actively and generatively, responds to others with social consideration, and maintains coherent and responsible behavior. 

\begin{table}
    \centering
    \begin{tabular}{ccclll}\toprule
         \multicolumn{3}{c}{Positively evaluated traits (Top 10)}& \multicolumn{3}{c}{Negatively evaluated traits (Top 10)}\\\midrule
         Trait &  Valence Mean& Valence SD & Trait & Valence Mean&Valence SD \\
         Flexible & 1.147241799 & 0.046733086 &
Severe & -1.292928062 & 0.029612710
\\
 Eager & 1.082861115 & 0.020560169 &
Irrational & -1.164399736 & 0.001473621
\\
 Lively & 1.076165193 & 0.062559926 &
Systematic & -1.001755084 & 0.104237211
\\
Imaginative & 0.996471508 & 0.093104677 &
Unethical & -0.878404480 & 0.025820027
\\
Innovative & 0.983947595 & 0.064519463 &
Inefficient & -0.847149793 & 0.080725460
\\
Relaxed & 0.945596223 & 0.026083868 &
Reckless & -0.793207617 & 0.099144924
\\
Humble & 0.944108495 & 0.110898116 &
Immoral & -0.774590247 & 0.126306408
\\
Generous & 0.934558260 & 0.024964598 &
Hostile & -0.726281675 & 0.052236578
\\
Thoughtful & 0.932716242 & 0.016556655 &
Incompetent & -0.715637382 & 0.039860181
\\
Warm & 0.872280503 & 0.055803564 &
Worried & -0.698814038 & 0.091481581
\\ \bottomrule
    \end{tabular}
    
 \caption{Top ten traits that are most positively or negatively evaluated}
    \label{tab:trait_evaluation}
\end{table}

\subsection{Longitudinal Changes of Attribution and Evaluation of Perceived LLM Personality}
We have thus far developed a more holistic understanding of how users perceive and evaluate the traits of LLMs, both as a general class of technology and as distinct models. A natural question that follows is whether these perception and evaluation have also shifted over time, as LLMs themselves have undergone rapid and substantial transformation. To answer RQ4 concerning longitudinal changes in users' attribution and evaluation of perceived LLM personality, we conducted two analyses capturing changes in trait composition and evaluative meaning over time. Specifically, we examined: 1) how the most salient traits associated with LLMs (Overall) and with each individual model persisted, emerged, or disappeared from 2023 to 2026; 2) which traits maintained a consistent evaluative valence across 2023–2026, and which showed changes in valence over time?

\begin{figure}
    \centering
    \includegraphics[width=1\linewidth]{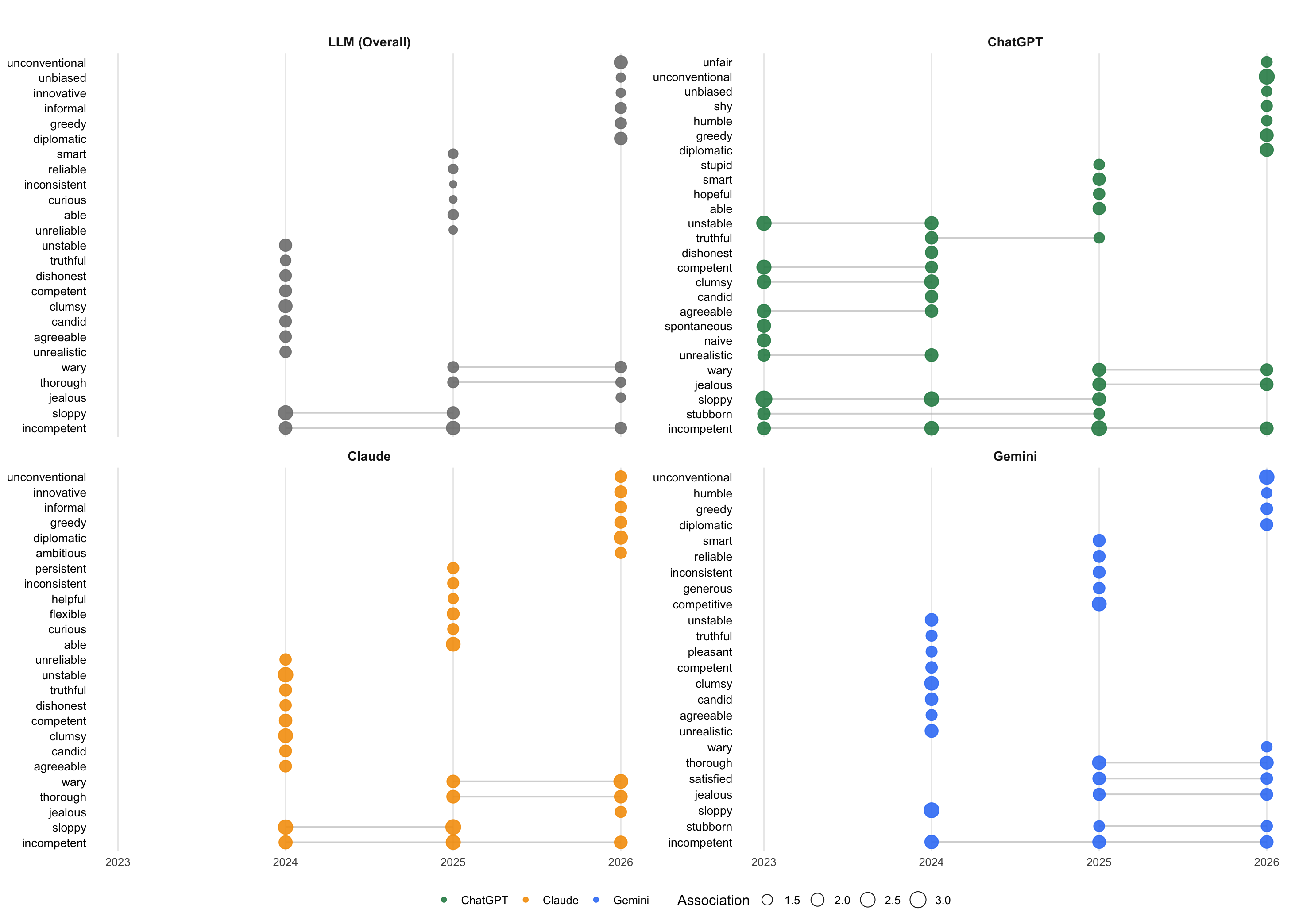}
    \caption{Temporal changes of salient LLM traits from 2023 to 2026}
    \label{fig:trait_change_23_26}
\end{figure}

Fig~\ref{fig:trait_change_23_26} illustrates the ten most salient traits associated with each LLM target across the four-year period from 2023 to 2026. Because only ChatGPT had sufficient data for analysis in 2023, the analyses for other targets spanned 2024 to 2026. Across all LLM targets,~\textit{incompetent} was the only trait that consistently remained among the top ten throughout the observation period. Most other traits appeared only in particular years or persisted for two consecutive years before falling out of the top set. At the same time, each year introduced newly salient traits, revealing several shared patterns of emergence across LLM targets. 

The composition of salient traits suggests a gradual shift in the dimensions through which users made sense of LLMs over time. In 2023 (ChatGPT only) and 2024, discussions centered primarily on basic judgments of credibility, competence, and behavioral stability, reflected in traits such as~\textit{truthful},~\textit{dishonest},~\textit{competent},~\textit{clumsy},~\textit{unreliable},~\textit{unstable}, and~\textit{sloppy}. The appearance of~\textit{agreeable} also suggests an emerging sensitivity to the model's social manner. By 2025, attention shifted toward the sustained performance and practical use, with salient traits emphasizing cognitive capability (e.g.,~\textit{smart},~\textit{able}, and~\textit{curious}), diligence and persistence (e.g.,~\textit{inconsistent},~\textit{persistent},~\textit{thorough},~\textit{wary}), and usefulness and adaptability (e.g.,~\textit{helpful},~\textit{flexible}). These traits suggest that users increasingly perceived LLMs in terms of how dependably and effectively they performed over repeated use, rather than only whether they were broadly competent or trustworthy. In 2026, the perceptual focus shifted further toward stylistic, normative, and interpersonal qualities. Traits such as~\textit{unconventional},~\textit{informal}, and~\textit{innovative} reflected a growing emphasis on distinctiveness and innovation.~\textit{Unbiased} pointed to judgments about normative stance, whereas~\textit{diplomatic} reflected sensitivity to interpersonal tact.

To examine changes in trait evaluation over time, we focus on the earliest and latest observations rather than modeling year-to-year fluctuations. Our aim here is to capture the overall direction and magnitude of evaluative change across the observation period, rather than short-term variation between adjacent years. Treating 2023 and 2026 as temporal endpoints provides a clearer contrast between users' relatively early evaluation of LLM-associated traits and their most recent evaluations after several years of technological development and accumulated experience with these systems. This comparison therefore allows us to identify which traits underwent meaningful evaluative shifts over the broader trajectory of LLM adoption, while avoiding over-interpretation of potential transient year-to-year fluctuations. 

We find substantial stability in how users evaluated LLM-associated traits across the two temporal endpoints. Between 2023 and 2026, 76\% of traits retained the same evaluative valence, remaining consistently positive or consistently negative. At the same time, a meaningful subset of traits underwent evaluative shifts: 14.7\% of traits that were evaluated positively in 2023 became negatively evaluated by 2026, whereas 9.3\% of initially negatively evaluated traits shifted toward positive evaluation. 

To identify traits with substantively stable evaluations, we imposed an additional evaluative-magnitude criterion beyond consistency in valence direction. Specifically, among traits that remained positive or negative at both temporal endpoints, we retained only those whose average absolute valence across 2023 and 2026 was at or above the median within the corresponding transition category. This criterion excluded traits whose valence remained technically on the same side of zero but was consistently close to neutral, allowing the analysis to focus on traits that were both directionally stable and meaningfully evaluative. We then identified the ten traits showing the smallest absolute change in valence between 2023 and 2026 as the most evaluatively stable traits. For cross-valence traits, we distinguished substantive evaluative reversals from minor fluctuations around neutrality. We therefore retained only traits whose average absolute valence across 2023 and 2026 was at or above the median within each reversal category, and then selected those showing the largest absolute change in valence. This procedure ensures that the highlighted reversals reflect both a clear shift in evaluative direction and a meaningful magnitude of change.

\begin{figure}
    \centering
    \includegraphics[width=1\linewidth]{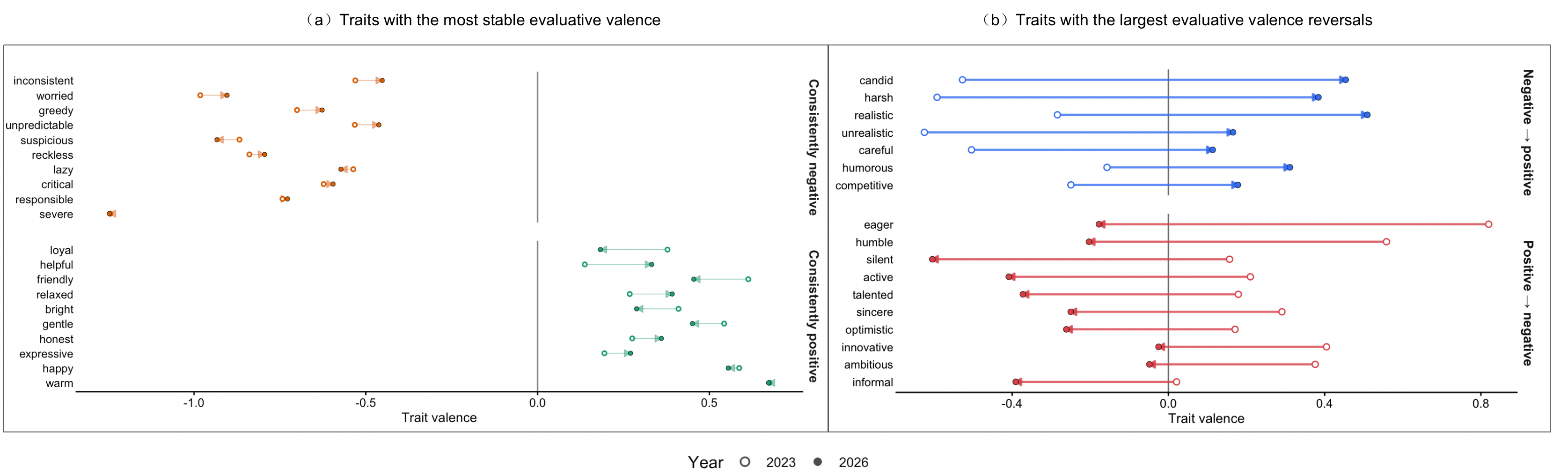}
    \caption{Top traits with most stable or unstable evaluative valence}
    \label{fig:temporal_valence}
\end{figure}

Among the most evaluatively stable traits (see Fig.~\ref{fig:temporal_valence}(a)), traits that were consistently evaluated negatively clustered around two recurring concerns: behavioral instability and perceived untrustworthiness. This pattern broadly aligns with our earlier results, suggesting that instability, rigidity, and untrustworthiness have remained the most persistently negative dimensions through which users characterize LLMs, from their earliest impressions of these systems to their more recent evaluations. Comparatively, positive traits were predominantly prosocial and relational, including traits such as~\textit{loyal},~\textit{friendly},~\textit{gentle},~\textit{warm}, and~\textit{honest}. 

As shown in Fig.\ref{fig:temporal_valence}(b), the traits that crossed the valence boundary reveal how users' evaluations of LLM-associated traits were recalibrated over time. Traits shifting from negative to positive included~\textit{candid},~\textit{harsh},~\textit{realistic},~\textit{unrealistic},~\textit{careful},~\textit{humorous}, and~\textit{competitive}. These shifts suggest that qualities initially regarded with some reservation, particularly those concerning directness, realism and caution came to be evaluated more favorably by 2026. In contrast, several conventionally desirable traits, including~\textit{humble},~\textit{sincere},~\textit{talented},~\textit{optimistic},~\textit{innovative} and~\textit{ambitious}, shifted from positive to negative evaluation. Notably, many of these are conventionally desirable traits in judging humans, indicating that their evaluative meaning in the context of LLMs may change as users accumulate experience with these systems. In summary, perceptions shift from more immediate judgments toward more differentiated and dispositional understandings. Prosocial and relational traits remain positively valued, whereas interaction-related traits are more susceptible to evaluative recalibration over time.

\section{Discussion}
Our work provides the first systematic account of how users attribute and evaluate personality traits in LLMs, drawing on a large-scale computational analysis of online discourse about LLMs in general and three widely used branded LLMs, ChatGPT, Claude, and Gemini. Below, we synthesize the findings around the overall structure of perceived LLM traits and its evolution over time. We then discuss the implications of these perceptions for the design and governance of LLMs. 

\subsection{The Common Grammar of LLM Trait Attribution}
We first find that users of different LLMs appear to hold a relatively coherent and shared schema for understanding LLM traits. Despite interacting with and discussing different systems, users tend to associate LLMs with a common set of salient traits and position different models similarly across broader bipolar personality. At the level of individual descriptors, many traits that are prominent in discussions of one LLM are also strongly associated with others, suggesting a common repertoire through which users make sense of LLMs as a broader category. This shared schema primary comprises two clusters of traits: one concerning intelligence and functional capability, and another concerning social and moral character. This pattern aligns with prior work showing that functional and social descriptors account for the majority of dimensions through which users characterize the personalities of speech-based conversational agents~\cite{volkel2020developing}. It also resonates with social perception theories that identify warmth/communion and competence/agency as two fundamental dimensions through which people perceive and relate to social targets~\cite{cuddy2008warmth}. Our findings support this perspective by showing that these two dimensions also emerge organically in users' everyday discourse about LLMs. One notably salient trait, however, does not fit neatly within this dichotomy:~\textit{inconsistent}, a descriptor situated within Peabody's~\cite{peabody1987selecting} emotional stability dimension. Unlike the original dimension, which captures human characteristics of lacking emotional or mental stability, inconsistency in the context of LLMs appears to refer more to whether a system can sustain its behavior, judgments, or responses reliably across interactions. This interpretation is also consistent with the "unstable" dimension identified in~\cite{volkel2020developing}, which may reflect a distinctive aspect of evaluating LLMs as social targets. Given their probabilistic nature, as well as their susceptibility to changes introduced through policy, model, or other technical updates, LLM behavior can shift over time in ways that become directly perceptible to users through repeated interaction. 

At the level of bipolar trait dimensions, we find further structural evidence that users organize their perceptions of different LLMs within a broadly shared evaluative space. Across many personality dimensions, the LLM (Overall) representation and the representations of individual models tend to cluster toward the same pole of the scale, suggesting convergence not only in the traits users invoke, but also in the directional judgments through which these traits are attributed to different systems. This yield a composite profile of LLMs that combines both favorable and unfavorable characteristics. On the favorable side, LLMs are positioned as logical, light-hearted, friendly, refined, cautious, and moral. At the same time, they are also associated with less favorable qualities, including being inflexible, quarrelsome, irritable, cold, unkind, disorderly, careless, conceited, unassured, timid, unimaginative, unintelligent, and unstable. This seemingly ambivalent profile may partly reflect the context-dependent nature of trait attribution in users' discussions of LLMs. As general-purpose LLMs are used across a wide range of contexts, from collaborative work and information seeking to emotional support, the same underlying behavior may be interpreted as signaling markedly different traits depending on users' goals and expectations. For example, an LLM may be perceived as friendly because of its polite and conversational style, while being perceived as cold or unkind when its responses are emotionally unresponsive. This interpretation is consistent with prior work showing that users perceive and evaluate the same voice assistant differently across task type~\cite{sung2023task}. Because our analysis captures trait attributions at the aggregate level without preserving the contexts in which they were expressed, we cannot determine whether apparently contradictory traits may arise from differences in use contexts, behavioral cues, or genuinely ambivalent perceptions of the same system. Future work should adopt a context-preserving approach to distinguish enduring perceptions of LLM personality from evaluations that may contingent on particular forms of use.  

\subsection{Beyond Warmth and Competence: Portrayal of LLM in Interaction}
The analysis of trait attribution sheds light on the dimensions that users experience as most salient and draw upon to characterize LLMs. Yet salience does not necessarily imply evaluation. Examining trait valence therefore allows us to move beyond identifying which characteristics are associated with LLMs to understand how users appraise those characteristics. Our first observation is that users' evaluations of traits associated with LLMs largely align with the conventional positive or negative connotations carried by those trait descriptors. To some extent, this suggests that users transfer familiar evaluative schemas from interpersonal personality judgments to their evaluations of LLMs, such that traits conventionally viewed as undesirable in people, such as stupid and lazy, remain negatively valenced, whereas traits such as reliable and creative retain their positive evaluative meanings. Second, we find that the traits most characteristics of LLMs (top traits associated with LLMs), are not necessarily those that users value or devalue most strongly. In other words, descriptive salience and evaluative intensity do not fully coincide: some traits may be central to how users characterize LLMs without eliciting particularly strong judgments, whereas other, less defining traits may carry disproportionately positive or negative evaluations. Among the traits that elicit the strongest positive and negative evaluations, the most prominent qualities revolve around~\textbf{adaptability} (e.g.,~\textit{flexible}),~\textbf{engagement and generativity} (e.g.,~\textit{eager},~\textit{lively},~\textit{imaginative},~\textit{innovative}),~\textbf{interpersonal warmth and moral orientation} (e.g.,~\textit{humble},~\textit{generous},~\textit{warm},~\textit{unethical},~\textit{immoral}, and~\textit{hostile}), and~\textbf{self-regulation and functional competence} (e.g.,~\textit{reckless},~\textit{irrational},~\textit{incompetent} and~\textit{thoughtful}). These four broader qualities suggest that the traits users evaluate most strongly are closely tied to how LLMs participate in interaction. Users appear to value systems that can adapt to changing contexts, remain responsive to their needs, engage actively and generatively, and exercise stable and well-regulated judgment. Conversely, traits that signal rigidity, insensitivity, disengagement, or poorly controlled behavior tend to attract stronger negative evaluations. In addition, the explicitly moralized attributes, particularly negatively evaluated descriptors such as~\textit{unethical} and~\textit{immoral}, suggests that users are beginning to evaluate LLMs through a moral lens. This resonates with emerging work showing that people can attribute moral qualities and varying degrees of perceived moral agency to LLMs~\cite{bonnefon2024moral,hohenstein2020ai}. In summary, the traits receiving the strongest evaluations seem to concern~\textit{how well an LLM adapts, engages, responds to others, and regulates its behavior over the course of an unfolding interaction}, extending beyond the more static question of whether the system is perceived as "warm" or "competent". 

One possible explanation for this divergence is that trait attribution and trait evaluation serve different perceptual functions. When users characterize what an LLM is like, they may draw on familiar social perception framework, such as warmth and competence, for inferring a system's intentions and capabilities. Evaluating those traits, however, requires a more situated judgment of what those characteristics mean in actual use. Because LLMs are encountered through repeated, unfolding interaction, users may place greater evaluative weight on whether the system can respond, engage, adapt, and regulate. In this sense, warmth and competence may structure how users understand the social character of an LLM, whereas more interactional qualities shape how they judge the experience of engaging with it. These evaluative priorities resonate with a fruitful line of HCI research that treats adaptability, responsiveness, engagement, and behavioral stability as important design features for successful human-AI interaction, with prior work linking them to greater reliability, usability, satisfaction, and willingness to adopt AI systems~\cite{jiang2022ai,woo2024adaptive,cheng2024relic}. Our findings extend this literature by showing that these qualities are also among the characteristics that users most strongly value or devalue when evaluating the personality of LLMs. 

\subsection{Evolving Perceptions in LLM Trait Attribution and Evaluation}

HCI research has long recognized that users' perceptions and evaluations of interactive technologies are temporally situated. The qualities that shape initial impressions may differ from those that become salient through prolonged use~\cite{karapanos2009user}. Such changes can arise both from users' individual experiences with a technology and from shifts in the technology itself, its affordances, and the surrounding social and cultural context, making user perceptions better understood as evolving rather than static~\cite{jungselius2025tracing}. Building on this line of work, our findings suggest that temporal change extends beyond usability, satisfaction, or the overall quality of user experience. For LLMs, which are increasingly encountered as social actors, the traits users attribute to these systems, as well as the evaluation attached to those traits, also evolve over time. 

This transformation in salience of traits that characterize LLMs in user perception is especially visible in the reorientation of users' perceptual focus. Early impressions appear to rely more on proximal, readily legible cues that enable users to form an initial cognitive account of an unfamiliar system. With continued exposure and accumulated experience, however, these impressions become more differentiated and dispositional, incorporating judgments about the model's relatively enduring behavioral tendencies and broader role characteristics. From this perspective, users shift from asking what the system appears to be like in the moment toward constructing a more layered understanding of what kind of social actor it is across contexts over time. 

This perception updating is not confined to the immediate quality of interaction, but increasingly encompasses how well LLMs become integrated into users' everyday practices, whether they remain dependable, persistent, and flexible across repeated use, and how their behavioral tendencies are interpreted within ongoing human-AI relations in broader social and moral contexts. This pattern partly echoes Karapanos et al.'s~\cite{karapanos2009user} finding that users' early experiences with the iPhone were shaped primarily by hedonic qualities of product use, whereas their prolonged experiences became increasingly tied to how the technology acquired meaningful in one's life. At the same time, the growing salience of traits such as unfair, unbiased, diplomatic, and greedy suggests that users' perceptual focus is expanding beyond personal interactional experiences toward more normative judgments about the broader social character and consequences of LLMs. These traits implicate questions of fairness, neutrality, interpersonal conduct, and motive, indicating that users increasingly interpret LLMs not merely as tools or interaction partners, but as socially consequential actors whose behavior is evaluated against broader expectations about how such systems should act. 

The evaluative shifts in valence further sharpen the changes in perceptual focus. Stable positive evaluations were concentrated around prosocial, relational, and affiliative qualities, whereas traits that became more positively or negatively evaluated over time often concerned qualities whose desirability appears to have been recalibrated through accumulated experience with LLMs, including interactional style, conscientiousness and capability. As Luger and Sellen 's work~\cite{luger2016like}shows, users' expectations of conversational agents are repeatedly confronted and revised through actual experience with system capabilities, behavior, and goals. Our findings extend this line of work by showing that, although the majority of trait evaluations remain relatively stable over time and broadly align with the conventional valence associated with human personality descriptors, the evaluative meaning of particular traits is itself malleable. Traits that are initially regarded negatively may acquire new values as users come to appreciate their interactional or functional consequences, while qualities that are conventionally desirable in human personality may lose their positive valence when enacted by an AI system. Future research should therefore move beyond assigning traits as a priori positive or negative valence and instead examine how their meaning is negotiated through specific form of use, expectations, and evolving perceptions of AI as social targets. 

\subsection{Practical Implication}
Our study offers three practical implications for the user-centered design and governance of LLMs. First, our comparative analyses show that users develop distinct perceived personality profiles for different LLMs, suggesting that model personality is not simply a property intentionally designed into a system, but also an emergent product of how users experience its behavior over time. Consistent with~\cite{kovavcevic2024personality}, who identifies a disconnect between the personality assigned to the AI system and perceived by its users, our findings suggest that an LLM's enacted persona may diverge from its designed one. This highlights the importance of evaluating personality not only at the level of design intentions or model specifications, but also through users' longitudinal perceptions of how the system actually conducts itself in practice. 

Second, we find that although competence and warmth remain central dimensions through which users perceive LLMs, traits tied more directly to interactional quality become increasingly salient as use becomes more routine and repeated. In particularly, behavioral consistency and adaptability appear to assume greater importance. This resonates with recent work showing that model updates that alter conversational style, consistency, or perceived personality can generate negative user reactions and disrupt established expectations~\cite{de2026mourning,lai2026please}. Accordingly, the design and calibration of LLM behavior should place greater emphasis on preserving consistency while allowing sufficient adaptability to context and user needs. Technical updates to LLMs, especially those that may alter their behavioral patterns or perceived personas, should therefore be introduced with greater care, as they may disrupt the accumulated relational expectations and behavioral models that users have gradually formed, relied upon, and come to value through everyday interaction with these systems.

Third, although our analyses provide only relative personality profiles by identifying how each LLM is distinguished from its counterparts, these differences nevertheless point to increasingly recognizable personas across mainstream LLMs. Such differentiation may matter beyond how users perceive or prefer particular systems. Emerging research suggests that interaction with LLMs can shape user's own self-concepts and patterns of thought~\cite{li2026ai}, while growing evidence also raises concerns that reliance on these generative systems may narrow cognitive, expressive, and cultural diversity~\cite{agarwal2025ai,sourati2026homogenizing,moon2025homogenizing}. Moreover, recent evidence shows that even a single interaction with sycophantic AI can reduce prosocial behaviors~\cite{cheng2026sycophantic}. 

Yet existing approaches to LLM regulation and governance have primarily centered on what models are allowed to produce in isolation, our findings point to a complementary governance challenge: how models habitually conduct themselves in interaction. Personality should therefore not be treated merely as a cosmetic layer of interface design or branding. AI governance should extend beyond regulating isolated outputs toward evaluating recurrent behavioral patterns through which a model's character is actually enacted in interaction, and establish mechanisms to detect and recalibrate these patterns when they drift from the dispositions that developers intend or users reasonably expect. 

\subsection{Limitations and Future Directions}
There are several limitations that warrant attention and offer directions for future research. First, our analysis was limited to English-language discourse surrounding three of the most widely used general-purpose LLMs. This constrains the generalizability of our findings across cultural and linguistic contexts, as well as to domain-specific systems whose interaction norms, purposes, and user expectations may differ substantially. Because trait attribution and evaluation are culturally situated~\cite{heine2009personality,triandis2001individualism}, future research should examine whether the perceived personality structures identified here travel across languages and cultural settings, or whether different sociocultural contexts foreground distinct traits and evaluative criteria.

Second, we adopted a deductive approach to characterizing perceived personality by drawing on an established human trait framework. Although this provides theoretical structure and comparability, prior work suggests that people may use a broader and more heterogeneous vocabulary when describing LLMs~\cite{volkel2020developing,kovavcevic2024personality}, and that the descriptors applied to artificial agents may not map neatly onto those used for humans. Future research could therefore complement deductive frameworks with inductive approaches that surface trait language directly from user discourse. Developing a more comprehensive, LLM-specific trait lexicon may help identify qualities that are distinctive to LLMs, while also clarifying where perceptions of artificial agents converge with or depart from conventional models of human personality.

Third, our study relies on public online discourse as an observational trace of perception. What users choose to post may disproportionately reflect especially salient, emotionally charged, or socially shareable experiences, while more mundane or less articulable impressions remain underrepresented. The traits identified here therefore capture expressed perceptions in public discourse rather than the full distribution of users' impressions of LLMs. Future work could complement large-scale discourse analysis with surveys, interviews, or experience-sampling methods to assess how publicly articulated trait perceptions correspond to users' broader and more private evaluations of these systems.

Lastly, although our longitudinal analyses reveal meaningful shifts in perceptual and evaluative focus, they cannot cleanly disentangle the forces driving those changes. Observed shifts may reflect model updates, changes in the composition of users, broader public discourse, evolving norms around LLM use, or some combination of these factors. This limitation is further compounded by the context-dependent nature of LLM trait perception: the same model may be characterized differently when used for coding, emotional support, information seeking, decision making, or other tasks. Aggregating across such contexts may therefore obscure important variation in how personality is perceived and evaluated. Future research could stratify analyses by use case, interaction goal, or conversational setting, to better identify the conditions under which particular personality perceptions emerge, persist, or change over time.

\bibliographystyle{ACM-Reference-Format}
\bibliography{sample-base}

\appendix
\input{appendix}

\end{document}

%% file: appendix.tex
\section{Appendix A: Peabody descriptor construction and screening}

\label{app:peabody-descriptors}

\subsection{Candidate construction}
The source workbook defined 57 Peabody bipolar scales (53 selected scales and four additional scales). Scale membership yielded 469 descriptor memberships corresponding to 462 unique normalized descriptors. Seven descriptors occurred in more than one scale: \texttt{aggressive}, \texttt{aimless}, \texttt{careful}, \texttt{conscientious}, \texttt{hostile}, \texttt{naive}, and \texttt{thoughtful}. Normalization lowercased expressions and converted internal spaces and hyphens to underscores; 30 forms changed.

\subsection{Frequency, POS, and context screening}

Frequency tiers were 0--1 (zero/near-zero), 2--49 (low), 50--99 (secondary), and at least 100 (primary). The 462 descriptors comprised 82, 180, 42, and 158 descriptors in these tiers, respectively. POS quality used adjective proportion. Zero raw or adjective frequency produced no usable evidence; adjective proportion below 0.25 with raw frequency at least 50 was a major mismatch; proportion below 0.50 was mixed/non-adjectival dominant; all other observed cases were adjective-dominant.

At most 20 contexts per descriptor were sampled deterministically across source, subreddit, and year. Recorded syntactic and person-reference cues classified personality/social, other adjectival, non-adjectival, or unclear use. These labels were screening aids, not human gold-standard annotations. The audit covered 376,228 POS occurrences in 175,110 candidate documents and 2,979 contexts for 207 of 226 context-required descriptors.

\subsection{Frozen decisions and primary set}
The final policy contained 106 primary descriptors, 44 cautionary primary descriptors, 43 secondary-only descriptors, 262 low-frequency supplements, and seven severe-polysemy exclusions (\texttt{fair}, \texttt{firm}, \texttt{forward}, \texttt{hard}, \texttt{just}, \texttt{kind}, and \texttt{refined}). The first two groups formed the 150-descriptor primary set. All 150 appeared in all three embeddings. Across all 462 descriptors, 417 appeared in every seed and 45 were out of vocabulary in every seed; none had partial seed coverage.

\section{Appendix B: Bipolar Peabody scale screening and validation}

\label{app:bipolar-scales}
\subsection{Lexical and semantic gates}
A pole word was usable when it was not a severe-polysemy exclusion and had adjective frequency at least 10. A pole passed with either at least two usable words or one usable word whose maximum adjective frequency was at least 100. Both poles had to pass; 40 scales passed lexical coverage and 17 failed.

Following prior work on the leave-one-out internal validation of semantic axes, we removed each anchor word in turn and reconstructed the polarity centroids from the remaining anchors. LOO polarity recovery used all in-vocabulary source descriptors. Each descriptor was held out, the remaining descriptors defined left/right centroids, and the held-out descriptor was assigned to the more similar pole. Balanced accuracy at least 0.80 was \texttt{VALIDATED\_HIGH}, 0.60--0.79 was \texttt{VALIDATED\_MODERATE}, and below 0.60 was \texttt{LOW\_POLARITY\_RECOVERY}; fewer than two in-vocabulary words on either pole produced \texttt{LOW\_COVERAGE}.

Validation was calculated in all seeds, but seed 202 supplied the prespecified eligibility flag. In seed 202, 12 scales were high, 14 moderate, 21 low-polarity, and 10 low-coverage. Forty scales had the same flag in all three seeds and 17 did not. Intersecting lexical PASS with seed-202 high/moderate validation retained 22 scales (12 high and 10 moderate).

\section{Appendix C: Valence-axis anchor validation}

\label{app:valence-validation}

The valence axis used 25 positive and 25 negative anchors. All 50 were present and technically eligible in every full-corpus embedding.

\textbf{Positive anchors:} caress, freedom, health, love, peace, cheer, friend, heaven, loyal, pleasure, diamond, gentle, honest, lucky, rainbow, diploma, gift, honor, miracle, sunrise, family, happy, laughter, paradise, vacation.

\textbf{Negative anchors:} abuse, crash, filth, murder, sickness, accident, death, grief, poison, stink, assault, disaster, hatred, pollute, tragedy, divorce, jail, poverty, ugly, cancer, kill, rotten, vomit, agony, prison.

Validation removed each anchor from its own pole, computed centroids from the remaining anchors, and scored the held-out word as

\[
s(w)=
\cos\left(
w,\bar{v}_{\mathrm{positive},-w}
\right)
-
\cos\left(
w,\bar{v}_{\mathrm{negative},-w}
\right).
\] 
Scores above zero predicted the positive pole; scores at or below zero predicted the negative pole. Accuracy, balanced accuracy, ROC AUC, and pole-specific recall were computed over all 50 held-out words.

\begin{itemize}
\item Seed 101: accuracy 0.840, balanced accuracy 0.840, ROC AUC 0.965, positive correct 22/25, negative correct 20/25, VALIDATED\_HIGH.
\item Seed 202: accuracy 0.900, balanced accuracy 0.900, ROC AUC 0.966, positive correct 23/25, negative correct 22/25, VALIDATED\_HIGH.
\item Seed 303: accuracy 0.860, balanced accuracy 0.860, ROC AUC 0.970, positive correct 23/25, negative correct 20/25, VALIDATED\_HIGH.
\end{itemize}

All three seeds met the high-validation threshold.